\documentclass[twocolumn]{autart}    

\usepackage{graphicx}          
\usepackage{amsmath,amssymb,amsfonts}
\usepackage{caption}
\usepackage{subcaption}
\usepackage{color}
\usepackage{xcolor}
\usepackage{booktabs}

\newcommand{\sig}{\textsuperscript{$\star$}}      
\newcommand{\reg}[1]{\hspace{1.6em}#1}            
\newcommand{\seg}[2]{#1~--~#2}

\makeatletter
\renewenvironment{pf}
  {\par\vskip-\lastskip            
   \vskip 3pt plus 1pt             
   \noindent\textbf{Proof.}\enspace\ignorespaces}
  {\hfill$\Box$\par\addvspace{6pt plus 2pt}}  
\makeatother

      \newtheorem{lem}{Lemma}
    \newtheorem{prop}{Proposition}
      \newtheorem{cor}{Corollary}
    \newtheorem{defn}{Definition}
      \newtheorem{rem}{Remark}
  \newtheorem{assum}{Assumption}
\newtheorem{property}{Property}

\begin{document}

\begin{frontmatter}

\title{Integral Directional Forgetting Control of a Robot Manipulator with Time-Varying Parameters\thanksref{footnoteinfo}} 

\thanks[footnoteinfo]{Corresponding author M.~Manchola.}

\author[su]{Miguel Manchola}\ead{mdmancho@syr.edu},
\author[su]{Nicholas Rubino}\ead{narubino@syr.edu},
\author[ufl]{Trivikram Satharasi}\ead{t.satharasi@ufl.edu},
\author[ufl]{Rushikesh Kamalapurkar}\ead{rkamalapurkar@ufl.edu},
\author[su]{Victor H. Duenas}\ead{vhduenas@syr.edu}

\address[su]{Department of Mechanical and Aerospace Engineering, Syracuse University, Syracuse, NY, USA}                                        
\address[ufl]{Department of Mechanical and Aerospace Engineering, University of Florida, Gainesville, FL, USA}


\begin{abstract}                          
Adaptive control estimates unknown parameters in uncertain nonlinear systems to improve tracking performance. Memory regressor extension (MRE) methods accumulate and strategically exploit input-output data to relax restrictive excitation requirements. Within MRE methods, forgetting-based MRE selectively discounts stored data to accommodate changing dynamics. However, traditional exponential forgetting uniformly decays stored information, causing estimator windup and degradation of parameter estimates under poor excitation. Directional forgetting (DF) selectively discards data to reduce estimator windup. However, existing DF methods are generally limited to first-order dynamics, require exact model knowledge, or neglect closed-loop tracking. This paper presents a nonlinear adaptive controller with oblique DF for uncertain Euler-Lagrange systems with time-varying parameters modeled as piecewise-constant. The developed method uses integral data-driven regressors to eliminate the need for second-order derivatives while achieving simultaneous kinematic tracking and parameter estimation. A Lyapunov-based analysis proves global exponential tracking and convergence of parameter estimates under finite excitation over an initial interval and persistent excitation only within the excited subspace thereafter. In experiments on a two-link planar robot manipulator, the developed method shortens parameter-estimation convergence time by 44--50\% versus integral concurrent learning and 29--34\% versus exponential forgetting ($p<0.05$), with faster tracking convergence, up to 25\% lower steady-state tracking errors at comparable control effort, and reliable parameter recovery under load changes.
\end{abstract}

\end{frontmatter}

\section{Introduction}
\label{sec:introduction}

As electro-mechanical systems increasingly operate in unstructured environments, identifying unknown system parameters becomes essential. Adaptive control addresses this challenge by combining real-time estimation of parametric uncertainty and rigorous stability theory \cite{annaswamy2021}. Adaptive controllers exploit parameter estimates to improve tracking performance to compensate for uncertainties. Whereas classical update laws use instantaneous data and require persistence of excitation (PE), memory regressor extension (MRE) techniques store past data to relax excitation requirements \cite{pan2024,chowdhary2010}. Full-data MRE accumulates the entire input-output history and guarantees exponential parameter convergence under a sufficient excitation condition (strictly weaker than PE) \cite{krause2003}. However, indiscriminately retaining all past data makes full-data MRE ill-suited to parameter variations and can cause unbounded parameter drift \cite{pan2024}. Robust modifications such as $\sigma$- or e-modification mitigate parameter variations and disturbances \cite{annaswamy2021}, but require bounds on the uncertainty and generally yield only a uniformly ultimately bounded result. These limitations motivate the development of novel adaptive approaches that use regressor data strategically, such as forgetting-data MRE methods, which selectively discard outdated information to accommodate dynamic changes without requiring robust modifications.\\
Forgetting-data MRE relies on a bounded information matrix (IM), a regressor matrix whose stored data are discounted through a forgetting factor \cite{ortega2020}. A widely used implementation, exponential forgetting (EF), applies a constant factor that penalizes past data with exponential decay and typically assumes PE \cite{hagglund1985}. Because EF forgets isotropically, the IM becomes ill-conditioned under poor PE conditions (i.e., insufficient information to excite the entire range of the regressor). This effect, known as estimator windup \cite{aastrom1995}, is undesirable because it increases sensitivity to measurement noise, yielding unreliable estimates and jerky control commands.\\
Directional forgetting (DF) was introduced to prevent windup. In DF, the IM is considered to have directions, and stored data are discounted only along selected directions by applying a matrix-valued forgetting factor. Early Bayesian DF forgets solely along the incoming-data direction \cite{kulhavy1987}, but may produce unbounded IM eigenvalues that slow parameter convergence. Subsequent methods orthogonally decompose the IM, applying forgetting only within the regressor subspace while preserving the orthogonal component \cite{cao2000}. More recently, oblique projection theory has been used to decompose the IM, discounting information specifically along the direction in which the estimates are updated, i.e., the subspace spanned by the product of the IM and the regressor \cite{lee2019,zhu2021,wen2024}. Although these methods yield a bounded, well-conditioned IM and prevent windup, they generally rely on PE, filtering, or exact model knowledge within the update law. Consequently, integrating oblique-projection DF into nonlinear adaptive trajectory tracking while relaxing the PE requirement and establishing closed-loop stability remains an open problem.\\
In this paper, a closed-loop nonlinear adaptive controller with oblique DF is developed for an uncertain Euler-Lagrange system with time-varying unknown parameters satisfying the linear-in-the-parameters (LIP) property. An IM, a forgetting matrix, and an auxiliary vector (driven by the input-output map) are constructed from integral data-driven regressors and input vectors to avoid higher-order derivatives. The forgetting matrix uses a regularized inverse, and forgetting is activated once a finite-excitation (FE) condition is satisfied. This paper extends the preliminary results in~\cite{manchola2026}, which considered constant parameters under PE, used a switching pseudoinverse in the forgetting matrix, and was validated only in simulation. The contributions of this paper are: (i) unlike existing oblique-projection DF schemes that require PE, filtering, or exact model knowledge in the update law, the IM is proven to remain uniformly bounded above and below, which guarantees globally exponential kinematic tracking and parameter-estimation convergence under FE over an initial interval and PE only within the excited subspace thereafter; (ii) under finite piecewise-constant parameter jumps, the composite error is proven to converge exponentially to a ball whose radius is set by the information-weighted jump sizes; and (iii) experimental validation on a two-link planar robot manipulator against exponential forgetting~\cite{hagglund1985} and integral concurrent learning~\cite{parikh2019}, demonstrating faster convergence of tracking errors and parameter estimates and lower steady-state tracking errors at comparable control effort, while keeping the IM well-conditioned enough to recover consistent estimates across discrete load changes.

\section{Dynamics}
\label{sec:dynamics}

The subsequent development is based on the general uncertain nonlinear Euler-Lagrange dynamics given by
\begin{align}
    \label{eqn:uncertain_el_dynamics}
    M(q(t),t) \ddot{q}(t) + V_m(q(t),\dot{q}(t),t) \dot{q}(t) + F_d \dot{q}(t)\nonumber \\
    + G(q(t),t) = \tau(t),
\end{align}
where $t\in[t_0,\infty)$ denotes time, $t_0\in\mathbb{R}_{\geq0}$ denotes the initial time, $q:\mathbb{R}_{\geq t_0}\to\mathbb{R}^n$ denotes a vector of measurable angular positions for $n$ joints, $\dot{q}:\mathbb{R}_{\geq t_0}\to\mathbb{R}^n$ denotes the measurable joint angular velocities, $\ddot{q}:\mathbb{R}_{\geq t_0}\to\mathbb{R}^n$ denotes the unmeasurable joint angular accelerations, $M:\mathbb{R}^n\times\mathbb{R}_{\geq t_0}\to\mathbb{R}^{n\times n}_{>0}$ denotes the unknown inertia, $V_m:\mathbb{R}^n\times\mathbb{R}^n\times\mathbb{R}_{\geq t_0}\to\mathbb{R}^{n\times n}$ denotes the centripetal-Coriolis effects, $G:\mathbb{R}^n\times\mathbb{R}_{\geq t_0}\to\mathbb{R}^n$ denotes the gravitational effects, $F_d\in\mathbb{R}^{n\times n}_{>0}$ denotes the viscous damping effects, and $\tau:\mathbb{R}_{\geq t_0}\to\mathbb{R}^n$ denotes the torque control input. The dynamics given in \eqref{eqn:uncertain_el_dynamics} satisfy the following properties

\begin{property}
    \label{prop:inertia}
    $M(q(t),t)$ is  symmetric, positive-definite and satisfies $\underline{m}\Vert\xi\Vert^2\leq\xi^\top M(q(t), t)\xi\leq\bar{m}\Vert\xi\Vert^2, \forall~\xi\in\mathbb{R}^n$, where $\Vert\cdot\Vert$ denotes the Euclidean norm and $\underline{m},\bar{m}\in\mathbb{R}_{>0}$ are known constants.
\end{property}

\begin{property}
    \label{prop:skew_symmetry}
      $\xi^\top[\dot{M}(q(t),t)-2V_m(q(t),\dot{q}(t),t)]\xi = 0, \forall~\xi\in\mathbb{R}^n$ due to skew-symmetry.
\end{property}

\begin{property}
    \label{prop:lip}
    $M(q(t),t)$, $V_m(q(t),\dot{q}(t),t)$, $G(q(t),t)$, and $F_d$ are linearly parameterizable and bounded given bounded arguments.
\end{property}

Given Property \ref{prop:lip}, the system in \eqref{eqn:uncertain_el_dynamics} can be linearly parameterized as $y_1(q(t),\dot{q}(t),\ddot{q}(t),t)\theta(t) = \tau(t)$, where $y_1:\mathbb{R}^n\times\mathbb{R}^n\times\mathbb{R}^n\times\mathbb{R}_{\geq t_0}\to\mathbb{R}^{n\times p}$ is a regressor matrix of known functions, and $\theta:\mathbb{R}_{\geq t_0}\to\mathbb{R}^p$ is the vector of piecewise-constant time-varying unknown parameters with finitely many jumps defined as
\begin{equation}
    \label{eq:piecewise-constant_theta}
    \theta(t) = \theta_0 + {\scriptstyle\sum}_{i=1}^k \Delta\theta_i \mathcal{H}(t-t_{\theta,i}),
\end{equation}
where $k\in\mathbb{Z}_{\ge 0}$ denotes the finite number of jumps, $\theta_0\in\mathbb{R}^p$ denotes the initial parameter vector, $\mathcal{H}(t):\mathbb{R}_{\geq t_0}\to\mathbb{R}$ denotes the Heaviside step function, and $\Delta\theta_i= \theta_i^+ - \theta_i^-\in\mathbb{R}^p$ and $t_{\theta,i}\in\mathbb{R}_{\geq t_0}$ denote the parameter change and time at jump $i$, respectively, where the superscripts $-$ and $+$ denote values pre- and post-jump.\\
The following assumptions and definition will be exploited in the subsequent control development and stability analysis in Sections \ref{sec:control_dev}--\ref{sec:stability_analysis_param_jumps}.

\begin{assum}
    \label{assum:theta_bounds}
    The unknown time-varying parameters $\theta(t)$ are contained in a known compact set $\Theta \triangleq \{\theta\in\mathbb{R}^p~|~\Vert\theta\Vert\leq\zeta_\theta\}$, where $\zeta_\theta\in\mathbb{R}_{>0}$ is a known positive constant.
\end{assum}

\begin{assum}
    \label{assump:piecewise_constant_theta}
    The unknown time-varying parameters $\theta(t)$ in \eqref{eq:piecewise-constant_theta} are piecewise constant, i.e., $\dot{\theta}(t)=0$ outside of parameter jumps.
\end{assum}

\begin{assum}
    \label{assum:parameter_jump_gap}
    Consecutive jumps are separated by at least one integration window, i.e., $t_{\theta,i+1} - t_{\theta,i} \geq \Delta t,~\forall i\in\{1,\dots,k-1\}$.
\end{assum}


\begin{defn}
    \label{def:fe_condition}
    A regressor matrix $y_{\text{fe}}:\mathbb{R}_{\geq t_0}\to\mathbb{R}^{n\times p}$ is said to be uniformly finitely exciting (uFE) over $[t_0,t_1]$ if there exists $\varepsilon\in\mathbb{R}_{>0}$, independent of $t_0$, $q(t_0)$, and $\hat\theta(t_0)$, such that $\int_{t_0}^{t_1}y_{\text{fe}}^\top(\rho)y_{\text{fe}}(\rho)d\rho \succeq \varepsilon\mathrm{I}_p$, where $\mathrm{I}_p$ is the p-dimensional identity matrix.
\end{defn}

\section{Control Development}
\label{sec:control_dev}

To quantify the kinematic tracking performance, the measurable position tracking error $e:\mathbb{R}_{\geq t_0}\to\mathbb{R}^n$, and the measurable filtered tracking error $r:\mathbb{R}_{\geq t_0}\to\mathbb{R}^n$ are defined as follows\footnote{For simplicity, functional dependencies are omitted from now on, unless needed for clarity.}\\[\abovedisplayskip]
\begin{minipage}{0.45\columnwidth}
\begin{equation}
    \label{eq:e_error}
    e \triangleq q_d - q,
\end{equation}
\end{minipage}
\hfill
\begin{minipage}{0.45\columnwidth}
\begin{equation}
    \label{eq:r_error}
    r \triangleq \dot{e} + \alpha e,
\end{equation}
\end{minipage}\\[\belowdisplayskip]
where $q_d: \mathbb{R}_{\geq t_0}\to\mathbb{R}^n$ denotes the twice-continuously differentiable, bounded desired position, and $\alpha\in\mathbb{R}_{>0}$  is a selectable constant control gain. The desired velocity and acceleration $\dot{q}_d,\ddot{q}_d\in\mathbb{R}^n$ are also designed to be bounded.\\
Taking the time derivative of \eqref{eq:r_error}, premultiplying by $M$, substituting the dynamics in \eqref{eqn:uncertain_el_dynamics}, using \eqref{eq:e_error} and \eqref{eq:r_error}, and leveraging Property \ref{prop:lip} yield the following open-loop error system
\begin{equation}
    \label{eq:open_loop_error_system}
    M\dot{r} = -\tau + y_2\theta(t) - V_m r,
\end{equation}
where $y_2:\mathbb{R}_{\geq t_0}\to\mathbb{R}^{n\times p}$ is a regressor matrix of known functions. The LIP terms in $y_2$ satisfy
\begin{equation}
    \label{eq:y2_theta}
    y_2\theta(t) = V_m(\dot{q}_d + \alpha e) + F_d\dot{q} + G + M(\ddot{q}_d + \alpha \dot{e}).
\end{equation}
The control input $\tau$ is designed as follows
\begin{equation}
    \label{eq:control_input}
    \tau \triangleq k_1 r + y_2\hat{\theta}(t) + e,
\end{equation}
where $k_1\in\mathbb{R}_{>0}^{n\times n}$ is a selectable constant, symmetric positive definite gain matrix and $\hat{\theta}(t):\mathbb{R}_{\geq t_0}\to\mathbb{R}^p$ denotes the adaptive estimate of the vector of time-varying piecewise-constant unknown parameters $\theta(t)$. The unmeasurable estimation error $\tilde{\theta}(t):\mathbb{R}_{\geq t_0}\to\mathbb{R}^p$ is defined as
\begin{equation}
    \label{eq:estimation_error}
    \tilde{\theta}(t) \triangleq \theta(t) - \hat{\theta}(t).
\end{equation}
Substituting the control input in \eqref{eq:control_input} in \eqref{eq:open_loop_error_system}, and using \eqref{eq:estimation_error} yield the following closed-loop error system
\begin{equation}
    \label{eq:closed_loop_error_system}
    M\dot{r} = -k_1 r + y_2\tilde{\theta}(t) - V_m r - e.
\end{equation}
To estimate the unknown parameters, an adaptive update law is designed as follows
\begin{equation}
    \label{eq:implementable_update_law}
    \dot{\hat{\theta}}(t) \triangleq \Gamma y_2^\top r - k_{\text{df}}\Gamma(\Omega\hat{\theta}(t) - \Lambda),
\end{equation}
where $\Gamma\in\mathbb{R}^{p\times p}$ is a selectable positive definite diagonal matrix, $k_{\text{df}}\in\mathbb{R}_{>0}$ is a selectable constant control gain, $\Omega:\mathbb{R}_{\geq t_0}\to\mathbb{R}^{p\times p}$ is an information matrix (IM) accumulating measured regressors, and $\Lambda:\mathbb{R}_{\geq t_0}\to\mathbb{R}^p$ is an auxiliary vector. This update law consists of two terms. The first one represents the classical gradient-based adaptive rule, which drives the parameter estimates toward reducing the tracking error. The second term leverages an integral DF (IDF) architecture, i.e., it forgets old data along the direction of new data.\\
The dynamics of the IM $\Omega$ and auxiliary vector $\Lambda$ are defined as
\begin{equation}
    \label{eq:info_matrix_dynamics}
    \dot{\Omega}(t) \triangleq \begin{cases}
        \mathcal{Y}^\top(t)\mathcal{Y}(t),~t\in[t_0,t_1)\\
        -F(t)\Omega(t) + \mathcal{Y}^\top(t)\mathcal{Y}(t),~t\geq t_1
    \end{cases},
\end{equation}
\begin{equation}
    \label{eq:auxiliary_vector_dynamics}
    \dot{\Lambda}(t) \triangleq \begin{cases}
        \mathcal{Y}^\top(t)\mathcal{U}(t),~t\in[t_0,t_1)\\
        -F(t)\Lambda(t) + \mathcal{Y}^\top(t)\mathcal{U}(t),~t\geq t_1
    \end{cases},
\end{equation}
where $\Omega(t_0) = \mathrm{O}_{p\times p}$, $\Lambda(t_0) = \mathrm{O}_{p\times 1}$, $\mathrm{O}_{p\times p}$ denotes the $p\times p$ null matrix, $F:\mathbb{R}_{\geq t_{0}}\to\mathbb{R}^{p\times p}$ denotes the forgetting matrix, and the auxiliary input function $\mathcal{U}:\mathbb{R}_{\geq t_{0}}\to\mathbb{R}^n$ and auxiliary output function $\mathcal{Y}:\mathbb{R}_{\geq t_{0}}\to\mathbb{R}^{n\times p}$ are defined, respectively, as follows\\
\begin{minipage}{0.49\columnwidth}
\begin{equation}
    \label{eq:auxiliary_input_function}
    \mathcal{U} \triangleq \int_{t_\Delta}^t \tau(\rho)\,d\rho,
\end{equation}
\end{minipage}
\hfill
\begin{minipage}{0.49\columnwidth}
\begin{equation}
    \label{eq:integral_regressor}
    \mathcal{Y} \triangleq \Phi + \int_{t_\Delta}^t \Psi(\rho)\,d\rho,
\end{equation}
\end{minipage}\\[\belowdisplayskip]
where $t_\Delta \triangleq \max\{t_0,~t-\Delta t\}$, $\Delta t\in\mathbb{R}_{>0}$ denotes a selectable integration window, and the auxiliary regressors $\Phi,\Psi:\mathbb{R}_{\geq t_{0}}\to\mathbb{R}^{n\times p}$ result from integrating both sides of \eqref{eqn:uncertain_el_dynamics} over $[t_\Delta,t]$ and integrating the inertial term $M\ddot{q}$ by parts. Specifically, let $y_M:\mathbb{R}^n\times\mathbb{R}^n\to\mathbb{R}^{n\times p}$ denote the known regressor satisfying $y_M(q(t),\dot{q}(t))\theta(t) = M(q(t),t)\dot{q}(t)$ by Property~\ref{prop:lip}. Then, the regressors of the boundary term and of the remaining integrand are, respectively,
\begin{equation}
    \label{eq:global_lip_part1}
    \Phi(t) \triangleq y_M(q(t),\dot{q}(t)) - y_M(q(t_\Delta),\dot{q}(t_\Delta)),
\end{equation}
\begin{equation}
    \label{eq:global_lip_part2}
    \begin{split}
    \Psi(t)\theta(t) &= -\dot{M}(q(t),t)\dot{q}(t) + V_m(q(t),\dot{q}(t),t)\dot{q}(t)\\
    &\quad + F_d\dot{q}(t) + G(q(t),t),~t\neq t_{\theta,i}.
    \end{split}
\end{equation}
The forgetting matrix $F$ in \eqref{eq:info_matrix_dynamics} and \eqref{eq:auxiliary_vector_dynamics} is defined using oblique projection theory \cite{wen2024} as
\begin{equation}
    \label{eq:forgetting_matrix}
    F \triangleq \mu\Omega\mathcal{Y}^\top \mathcal{R}\mathcal{Y},
\end{equation}
where $\mu\in\mathbb{R}_{>0}$ is a selectable constant forgetting factor and  $\mathcal{R}:\mathbb{R}_{\geq t_0}\to\mathbb{R}^{n\times n}$ is designed as $\mathcal{R} \triangleq (\mathcal{Y}\Omega\mathcal{Y}^\top + \eta\mathrm{I}_n)^{-1}$, where $\eta\in\mathbb{R}_{>0}$ is a positive constant selected to guarantee a well-conditioned inverse.\\
Whenever $\theta$ is constant on $[t_\Delta,t]$, i.e., $t\notin[t_{\theta,i},t_{\theta,i}+\Delta t)$, substituting \eqref{eq:auxiliary_input_function}-\eqref{eq:global_lip_part2} into the integral of \eqref{eqn:uncertain_el_dynamics} over $[t_\Delta,t]$ yields
\begin{equation}
    \label{eq:global_lip_segregation}
    \mathcal{Y}(t)\theta(t) = \mathcal{U}(t),~t\notin [t_{\theta,i},t_{\theta,i}+\Delta t).
\end{equation}
Before the first jump, $\theta$ is constant and \eqref{eq:global_lip_segregation} holds on $[t_0,t]$. Hence, post-multiplying the dynamics of the IM in \eqref{eq:info_matrix_dynamics} by $\theta$ for both cases, and using \eqref{eq:global_lip_segregation} and \eqref{eq:auxiliary_vector_dynamics} yield
\begin{equation}
    \label{eq:info_auxiliary_matrices_relationship}
    \Lambda(t) = \Omega(t)\theta(t),~t\in[t_0,t_{\theta,1}),
\end{equation}
where $t_{\theta,1}\triangleq\infty$ if $k=0$. After the first jump, $\Lambda\neq\Omega\theta$ in general, which is addressed analytically in Section~\ref{sec:stability_analysis_param_jumps}. Using \eqref{eq:info_auxiliary_matrices_relationship} and the estimation error in \eqref{eq:estimation_error}, the update law in \eqref{eq:implementable_update_law} can be written in its analytic form as follows
\begin{equation}
    \label{eq:analytical_update_law}
    \dot{\hat{\theta}}(t) = \Gamma y_2^\top r + k_{\text{df}}\Gamma\Omega\tilde{\theta}(t),~t\in[t_0,t_{\theta,1}).
\end{equation}
The following assumptions on the integral regressor $\mathcal{Y}$ in \eqref{eq:integral_regressor} will be leveraged in the stability analysis in Sections~\ref{sec:stability_analysis_no_param_jumps}-\ref{sec:stability_analysis_param_jumps}.

\begin{assum}
    \label{assump:fe_integral_regressor}
    The integral regressor $\mathcal{Y}$ in \eqref{eq:integral_regressor} is uFE (as in Definition \ref{def:fe_condition}) over some interval $[t_0,t_1]$.
\end{assum}

\begin{assum}
\label{assump:orthogonal_decomp}
There exists a fixed $m$-dimensional subspace $\phi\subseteq\mathbb{R}^p$ within which the integral regressor $\mathcal{Y}$ in \eqref{eq:integral_regressor} is uniformly persistently exciting (uPE), i.e., there exists an orthogonal matrix $U = [U_1~U_2]$, where $U_1\in\mathbb{R}^{p\times m}$ spans $\phi$ and $U_2\in\mathbb{R}^{p\times(p-m)}$ spans the orthogonal complement $\phi^\perp$, such that $\mathcal{Y}(t)U_2 = \mathrm{O}_{n\times(p-m)},~\forall t\geq t_1$ and there exist constants $\mathrm{T},\varsigma\in\mathbb{R}_{>0}$, independent of $t_0$, $q(t_0)$, and $\hat\theta(t_0)$, such that $\int_t^{t+\mathrm{T}} U_1^\top\mathcal{Y}^\top(\rho)\mathcal{Y}(\rho)U_1 d\rho \succeq \varsigma\mathrm{I}_m,~\forall t\geq t_1$.
\end{assum}
Define the window residual $\nu:\mathbb{R}_{\geq t_0}\to\mathbb{R}^n$ as
\begin{equation}
    \label{eq:window_residual}
    \nu \triangleq \mathcal{U} - \mathcal{Y}\theta.
\end{equation}
If $t_{\theta,i}\in[t_\Delta,t]$, the term $M\ddot q$ in the integral of \eqref{eqn:uncertain_el_dynamics} cannot be integrated by parts over the whole window because $M$ jumps at $t_{\theta,i}$. To make the integration window explicit, let $\mathcal{Y}_{[t',t'']}\triangleq y_M(q(t''),\dot{q}(t''))-y_M(q(t'),\dot{q}(t'))+\int_{t'}^{t''}\Psi(\rho)d\rho$ denote the integral regressor over $[t',t'']$, $t_0\le t'\le t''$, so that $\mathcal{Y}(t)=\mathcal{Y}_{[t_\Delta,t]}=\mathcal{Y}_{[t_\Delta,t_{\theta,i}]}+\mathcal{Y}_{[t_{\theta,i},t]}$ by \eqref{eq:integral_regressor} and \eqref{eq:global_lip_part1}. Thus, splitting the integral at $t_{\theta,i}$ and integrating by parts on each piece (pre- and post-jump, where $\theta$ is constant under Assumption \ref{assump:piecewise_constant_theta}) yield, under Assumption \ref{assum:parameter_jump_gap}, $\mathcal{U}(t)=\mathcal{Y}_{[t_\Delta,t_{\theta,i}]}\theta_i^-+\mathcal{Y}_{[t_{\theta,i},t]}\theta_i^+$ and, hence,
\begin{equation}
    \label{eq:window_residual_under_jump}
    \nu(t) = \begin{cases}
        -\mathcal{Y}_{[t_\Delta,t_{\theta,i}]}\Delta\theta_i,~t\in[t_{\theta,i},~t_{\theta,i} + \Delta t),\\
        \mathrm{O}_{n\times 1},~\text{otherwise},
    \end{cases}
\end{equation}
where the pre-jump window $[t_\Delta,t_{\theta,i}]$ has length $t_{\theta,i}-t_\Delta\le\Delta t$, which vanishes as $t\to t_{\theta,i}+\Delta t$. The residual energy $\mathcal{E}_i\in\mathbb{R}_{\geq 0}$ is defined and upper bounded as
\begin{equation}
    \label{eq:residual_energy}
    \mathcal{E}_i \triangleq \textstyle\int_{t_{\theta,i}}^{t_{\theta,i}+\Delta t} \Vert\nu(\rho)\Vert^2 d\rho \leq \Delta t(\bar{y}_i^-)^2\Vert\Delta\theta_i\Vert^2,
\end{equation}
where $\bar y_i^-\triangleq\sup_{t\in[t_{\theta,i},t_{\theta,i}+\Delta t)}\|\mathcal{Y}_{[t_\Delta,t_{\theta,i}]}\|$, and depends only on
$q,\dot q$ over $[t_{\theta,i}-\Delta t,\,t_{\theta,i}]$. If the solution exists on $[t_0,t_{\theta,i}]$ and $q,\dot q$ are bounded on this compact interval, then $\bar y_i^-$ is finite by Property \ref{prop:lip}. Taking the supremum removes the dependence on $t$ within the window, so $\bar y_i^-$ and $\mathcal{E}_i$ are constants. They depend on $i$ through $t_{\theta,i}$ and the pre-jump solution, and no bound independent of the number of jumps is derived for them, which suffices because $k$ is finite.\\
Define the auxiliary mismatch $\tilde{\Lambda}:\mathbb{R}_{\geq t_0}\to\mathbb{R}^p$ as
\begin{equation}
    \label{eq:auxiliary_mismatch}
    \tilde{\Lambda} \triangleq \Lambda - \Omega\theta. 
\end{equation}
From \eqref{eq:info_matrix_dynamics}, \eqref{eq:auxiliary_vector_dynamics}, and \eqref{eq:window_residual}, the dynamics of the auxiliary mismatch are given by
\begin{equation}
    \label{eq:auxiliary_mismatch_dynamics}
    \dot{\tilde{\Lambda}} = \begin{cases}
        \mathcal{Y}^\top\nu,~t\in[t_0,t_1),\\
        -F\tilde{\Lambda} + \mathcal{Y}^\top\nu,~t\geq t_1
    \end{cases},~t\neq t_{\theta,i},~\tilde{\Lambda}(t_0) = 0.
\end{equation}
At each jump instant, $\Omega$ and $\Lambda$ are continuous while $\theta$ jumps, so $\tilde\Lambda$ is reset instantaneously as 
\begin{equation}
    \label{eq:lambda_tilde_jump}
    \tilde\Lambda(t_{\theta,i}^+)=\tilde\Lambda(t_{\theta,i}^-) -\Omega(t_{\theta,i})\Delta\theta_i;
\end{equation}
the window $[t_{\theta,i},t_{\theta,i}+\Delta t)$ contributes only through $\nu$. The implementable update law in \eqref{eq:implementable_update_law} can be rewritten using \eqref{eq:auxiliary_mismatch} into its analytical form under parameter jumps as
\begin{equation}
    \label{eq:analytical_update_law_parameter_jumps}
    \dot{\hat{\theta}} = \Gamma y_2^\top r + k_{\text{df}}\Gamma(\Omega\tilde{\theta} + \tilde{\Lambda}).
\end{equation}

\section{Stability Analysis Under No Parameter Jumps}
\label{sec:stability_analysis_no_param_jumps}

The following lemma and theorem establish the stability of the adaptive controller in \eqref{eq:control_input}. Lemma \ref{lem:lower-bound_q_df_dynamics} derives a lower bound on the decomposed forgetting dynamics. Theorem \ref{thm:info_matrix_bounds} leverages Lemmas \ref{lem:lower-bound_q_df_dynamics} and \cite[Lem. 1]{ogri2026} to prove that the IM $\Omega$ in \eqref{eq:info_matrix_dynamics} is uniformly positive definite and bounded, respectively. These results are then leveraged in Theorem \ref{th:stability_result} to establish global exponential kinematic tracking and parameter-estimation convergence under Assumptions \ref{assum:theta_bounds}-\ref{assump:orthogonal_decomp} and in the absence of parameter jumps. The stability results are stated in terms of the composite error vector $z:\mathbb{R}_{\geq t_0}\to\mathbb{R}^{2n+p}$, defined as
\begin{equation}
    \label{eq:z_error}
    z \triangleq [e^\top~r^\top~\tilde{\theta}^\top]^\top .
\end{equation}


\begin{lem}
\label{lem:lower-bound_q_df_dynamics}
Consider the $m$-dimensional directional-forgetting dynamics
\begin{equation}
    \label{eq:q_df_dynamics}
    \dot{A}(t) = Q^\top(t)Q(t) - \mu A(t)Q^\top(t)\mathcal{R}_A(t)Q(t)A(t),
\end{equation}
where $\mathcal{R}_A(t)\triangleq\big(Q(t)A(t)Q^\top(t)+\eta\mathrm{I}_n\big)^{-1}$, $A(t_1) \succ 0$. If $Q:\mathbb{R}_{\geq t_1}\to\mathbb{R}^{n\times m}$ is measurable, locally essentially bounded and uPE as in Assumption \ref{assump:orthogonal_decomp} on $[t_1,~\infty)$ with constants $\mathrm{T},\varsigma\in\mathbb{R}_{>0}$, then there exists a constant $\zeta_A\in\mathbb{R}_{>0}$ such that $A(t) \succeq \zeta_A \mathrm{I}_m,~\forall t\geq t_1$, where $\zeta_A \triangleq \exp(-\mu\mathrm{T})\min\{\lambda_{\min}\{A(t_1)\}, \varsigma\}\in\mathbb{R}_{>0}$ for all $t$ in the interval of existence of the solution of \eqref{eq:q_df_dynamics} starting from $(t_1,A(t_1))$, where $\lambda_{\min}\{\cdot\}$, $\lambda_{\max}\{\cdot\}$ denote the minimum and maximum eigenvalues, respectively.
\end{lem}
\begin{pf}
The proof is adapted from that of \cite[Lem.~2]{ogri2026}, with the trace-normalized forgetting term in~\cite{ogri2026} replaced by the regularized inverse in \eqref{eq:q_df_dynamics}. Defining $W\triangleq QA^{1/2}\in\mathbb{R}^{n\times m}$, the push-through identity gives $H\triangleq A^{1/2}Q^\top\mathcal{R}_AQA^{1/2}=W^\top(WW^\top+\eta I_n)^{-1}W=I_m-\eta(W^\top W+\eta I_m)^{-1}\prec I_m$. Hence, $\lambda_{\max}\{H\}<1$, and $v^\top AQ^\top\mathcal{R}_AQAv\le v^\top Av$ for every unit $v\in\mathbb{R}^m$.
\end{pf}





\begin{thm}
\label{thm:info_matrix_bounds}
Let Assumptions \ref{assum:theta_bounds}-\ref{assum:parameter_jump_gap} hold, and let $[t_0,\sigma)$, $\sigma\in\mathbb{R}_{>t_0}\cup\{\infty\}$, be an interval on which the closed-loop solution exists. If $\sigma>t_1$, then
\begin{equation}
    \label{eq:info_matrix_lower_bound}
    \underline{\varrho}\mathrm{I}_p \preceq \Omega(t),~\forall t\in[t_1,\sigma),
\end{equation}
where $\underline{\varrho}\in\mathbb{R}_{>0}$ depends only on $\Omega(t_1)$, $\mu$, $\mathrm{T}$, and $\varsigma$. If, in addition, there exists $\bar y\in\mathbb{R}_{>0}$ such that $\|\mathcal{Y}\|\le\bar y$ for almost all $t\in[t_0,\sigma)$, then there exists $\bar\varrho\in\mathbb{R}_{>0}$ such that
\begin{equation}
    \label{eq:info_matrix_upper_bound}
    \Omega(t) \preceq \bar{\varrho}\mathrm{I}_p,~\forall t\in[t_0,\sigma).
\end{equation}
\end{thm}
\begin{pf}
The proof follows that of \cite[Thm.~2]{ogri2026} leveraging Lemma~\ref{lem:lower-bound_q_df_dynamics} in place of \cite[Lem.~2]{ogri2026}. Let $\lambda_\Omega\triangleq\lambda_{\max}\{\Omega\}$ with unit eigenvector $w$. On $[t_0,\sigma)$, $q$ and $\dot q$ are continuous, so $\mathcal{Y}$ is measurable and locally essentially bounded, which is all that Lemma~\ref{lem:lower-bound_q_df_dynamics} requires to establish \eqref{eq:info_matrix_lower_bound}, and the resulting $\underline{\varrho}$ depends only on $\Omega(t_1)$, $\mu$, $\mathrm{T}$, and $\varsigma$, not on $\bar y$. To establish the upper bound in~\eqref{eq:info_matrix_upper_bound}, $\mathcal{R}\succeq(\lambda_\Omega\bar y^2+\eta)^{-1}\mathrm{I}_n$ and \cite[Lem. 1]{ogri2026} yield $\dot\lambda_\Omega\le\|\mathcal{Y}w\|^2\big(1-\mu\lambda_\Omega^2/(\lambda_\Omega\bar y^2+\eta)\big)$, hence $\lambda_\Omega\le\bar\varrho\triangleq\max\{\bar y^2(t_1-t_0),\lambda^\star\}$, $\lambda^\star\triangleq[\bar y^2+(\bar y^4+4\mu\eta)^{1/2}]/(2\mu)$.
\end{pf}


\begin{thm}
    \label{th:stability_result}
    \textit{\textbf{(Stability under no parameter jumps)}} Let Assumptions \ref{assum:theta_bounds}-\ref{assump:orthogonal_decomp} hold and let $\theta$ have no jumps ($k=0$). Given the closed-loop error system in \eqref{eq:closed_loop_error_system}, the control input \eqref{eq:control_input} and the adaptive update law in \eqref{eq:implementable_update_law} achieve global exponential kinematic tracking and parameter estimation convergence, provided the system satisfies the uFE condition in Definition \ref{def:fe_condition}, in the sense that
    \begin{equation}
        \label{eq:ultimate_exponential_result} 
        \Vert z(t)\Vert \leq \big(\tfrac{\beta_2}{\beta_1}\big)^{1/2}\Vert z(t_0)\Vert \exp{\big(\tfrac{-\Xi}{2\beta_2}(t-t_1)\big)},~\forall~t\geq t_0,
    \end{equation}
    where $\Xi=\min(\alpha,\lambda_{\min}\{k_1\},k_{\text{df}}\underline{\varrho})$.
\end{thm}

\begin{pf}
Let $V:\mathbb{R}^{2n+p}\times\mathbb{R}_{\geq t_0}\to\mathbb{R}_{\geq0}$ be a continuously differentiable, positive definite, Lyapunov function candidate defined as
\begin{equation}
    \label{eq:lyapunov_function}
    V = \tfrac{1}{2}e^\top e + \tfrac{1}{2}r^\top Mr + \tfrac{1}{2}\tilde{\theta}^\top\Gamma^{-1}\tilde{\theta},
\end{equation}
which satisfies the following inequalities
\begin{equation}
    \label{eq:rayleigh_relation}
    \beta_1\Vert z\Vert^2 \leq V(z,t) \leq \beta_2\Vert z\Vert^2,
\end{equation}
where $\beta_1 = \text{min}\{1/2, \underline{m}/2,\lambda_{\min}\{\Gamma^{-1}\}/2\}\in\mathbb{R}_{>0}$ and $\beta_2 = \text{max}\{1/2, \bar{m}/2,\lambda_{\max}\{\Gamma^{-1}\}/2\}\in\mathbb{R}_{>0}$, and $\underline{m}$ and $\bar{m}$ are bounds from Property \ref{prop:inertia}.\\
Let $[t_0,\sigma)$, $\sigma\in\mathbb{R}_{>t_0}\cup\{\infty\}$, denote the maximal interval of existence of its solution. 
Taking the time derivative of \eqref{eq:lyapunov_function}, substituting the error dynamics in \eqref{eq:r_error}, the closed-loop error system in \eqref{eq:closed_loop_error_system} and the adaptive update law in \eqref{eq:analytical_update_law}, using Property \ref{prop:skew_symmetry}, and canceling common terms yield
\begin{equation}
    \label{eq:lyapunov_derivative}
    \dot{V} = -\alpha e^\top e - r^\top k_1 r - k_{\text{df}}\tilde{\theta}^\top \Omega\tilde{\theta}.
\end{equation}

\emph{Case 1:} When $t\in[t_0,\min\{t_1,\sigma\})$, the IM $\Omega$ has not satisfied the uFE condition in Definition \ref{def:fe_condition} yet. Thus, $\Omega$ is positive semi-definite, and \eqref{eq:lyapunov_derivative} is upper bounded as
$\dot{V} \leq -\alpha e^\top e - r^\top k_1 r \leq 0$. Hence, $V(t)\le V(t_0)$ and, by \eqref{eq:rayleigh_relation}, $\|z(t)\|\le\sqrt{\beta_2/\beta_1}\|z(t_0)\|$ on $[t_0,\min\{t_1,\sigma\})$. The signal chasing at the end of this proof, applied on $[t_0,\min\{t_1,\sigma\})$, then bounds all signals on this interval by constants independent of $\sigma$, so $\sigma>t_1$, i.e., the solution reaches the uFE instant $t_1$ in Assumption~\ref{assump:fe_integral_regressor}. Furthermore, since $\dot{V}(z(t))\leq 0$, $V(z(\mathrm{t_1})) \leq V(z(t_0))$, and therefore, from \eqref{eq:rayleigh_relation},
\begin{equation}
    \label{eq:z_inequality}
    \Vert z(\mathrm{t_1})\Vert \leq \big(\tfrac{\beta_2}{\beta_1}\big)^{1/2}\Vert z(t_0)\Vert.
\end{equation}
\emph{Case 2:} When $t\in[\mathrm{t_1},\sigma)$, the uFE condition in Definition \ref{def:fe_condition} has been satisfied, and the lower bound in \eqref{eq:info_matrix_lower_bound} in Theorem \ref{thm:info_matrix_bounds} holds on $[t_1,\sigma)$ without requiring a uniform bound on $\mathcal{Y}$, and thus \eqref{eq:lyapunov_derivative} is upper bounded as
\begin{equation}
    \label{eq:lyapunov_inequality_pe_condition}
    \dot{V} \leq -\alpha\Vert e\Vert^2 - \lambda_{\min}\{k_1\}\Vert r\Vert^2 - k_{\text{df}}\underline{\varrho}\Vert\tilde{\theta}\Vert^2 \leq -\Xi \Vert z\Vert^2.
\end{equation}
Solving the differential inequality in \eqref{eq:lyapunov_inequality_pe_condition} by the Comparison Lemma \cite[Lemma 3.4]{Khalil2002}, using \eqref{eq:rayleigh_relation}, yields $V(t)\le V(t_1)\exp\!\big(-\tfrac{\Xi}{\beta_2}(t-t_1)\big)$ on $[t_1,\sigma)$. Since $V(t_1)\le V(t_0)$ by Case~1, the inequalities in \eqref{eq:rayleigh_relation} yield \eqref{eq:ultimate_exponential_result} on $[t_1,\sigma)$. On $[t_0,t_1)$, \eqref{eq:ultimate_exponential_result} follows from Case~1, since the exponential factor is not smaller than one. Given \eqref{eq:z_inequality}-\eqref{eq:lyapunov_inequality_pe_condition}, then $V(t)\leq V(t_0)$ for all $t\in[t_0,\sigma)$, and consequently $e,r,\tilde{\theta}\in\mathcal{L}_\infty$ from \eqref{eq:lyapunov_function}, which implies that $\dot{e}\in\mathcal{L}_\infty$ from \eqref{eq:r_error}, and $\hat{\theta}\in\mathcal{L}_\infty$ from \eqref{eq:estimation_error}. Since $e,\dot{e}\in\mathcal{L}_\infty$, $q,\dot{q}\in\mathcal{L}_\infty$ from \eqref{eq:e_error} and \eqref{eq:r_error}. This implies that $y_2,\Phi,\Psi\in\mathcal{L}_\infty$ using Property \ref{prop:lip} from \eqref{eq:y2_theta}, \eqref{eq:global_lip_part1} and \eqref{eq:global_lip_part2}, respectively. Since $\Phi,\Psi\in\mathcal{L}_\infty$, then $\mathcal{Y}\in\mathcal{L}_\infty$ in \eqref{eq:integral_regressor}. Since $\mathcal{Y}\in\mathcal{L}_\infty$, there exists $\bar y$, independent of $\sigma$, such that $\|\mathcal{Y}\|\le\bar y$ on $[t_0,\sigma)$, so the upper bound in \eqref{eq:info_matrix_upper_bound} in Theorem \ref{thm:info_matrix_bounds} holds, and thus, $\Omega\in\mathcal{L}_\infty$ by \eqref{eq:info_matrix_upper_bound}. Given $y_2\in\mathcal{L}_\infty$, and $\Omega\in\mathcal{L}_\infty$ from Theorem \ref{thm:info_matrix_bounds}, $\dot{\hat{\theta}}\in\mathcal{L}_\infty$ in \eqref{eq:analytical_update_law} and $\Lambda\in\mathcal{L}_\infty$ in \eqref{eq:info_auxiliary_matrices_relationship}. Further, $\tau\in\mathcal{L}_\infty$ in \eqref{eq:control_input} which implies $\mathcal{U}\in\mathcal{L}_\infty$ from \eqref{eq:auxiliary_input_function}. Since $\Omega,\Lambda,\mathcal{Y},\mathcal{U}\in\mathcal{L}_\infty$, and given Theorem \ref{thm:info_matrix_bounds}, then $\dot{\Omega},\dot{\Lambda}\in\mathcal{L}_\infty$ in \eqref{eq:info_matrix_dynamics} and \eqref{eq:auxiliary_vector_dynamics}, respectively. Finally, given $q,\dot{q},\tau\in\mathcal{L}_\infty$ and Property \ref{prop:lip}, $\ddot{q}\in\mathcal{L}_\infty$ in \eqref{eqn:uncertain_el_dynamics}. Since all bounds are independent of $\sigma$, the solution can be continued, and \eqref{eq:ultimate_exponential_result} holds for all $t\ge t_0$.
\end{pf}

\section{Stability Analysis Under Parameter Jumps}
\label{sec:stability_analysis_param_jumps}

When the parameters jump, \eqref{eq:global_lip_segregation} fails within each window $[t_{\theta,i},t_{\theta,i}+\Delta t)$ and \eqref{eq:info_auxiliary_matrices_relationship} fails from the first jump onward because the input-output data stored in $\Omega$ and $\Lambda$ become inconsistent with the parameter changes. Lemma~\ref{lem:mismatch_energy_bound} quantifies this inconsistency through the mismatch energy $\mathcal{W}$ in \eqref{eq:mismatch_energy} and shows that it is bounded by the information-weighted jump sizes $\bar{\mathcal{W}}_i$ in \eqref{eq:mismatch_energy_bound}, which depend only on the solution before each jump. Theorem~\ref{th:stability_parameter_jumps} leverages Theorem~\ref{thm:info_matrix_bounds} and Lemma~\ref{lem:mismatch_energy_bound} to show, by induction over the jump intervals, that the closed-loop solution exists for all time, and that, after each jump, the composite error $z$ converges exponentially to a ball whose radius is set by $\bar{\mathcal{W}}_i$.

\begin{rem}
    \label{rem:estimation_error_mismatch}
    Solutions of the closed-loop error system in \eqref{eq:closed_loop_error_system} are absolutely continuous, so $q$ and $\dot{q}$ are continuous at $t_{\theta,i}$. The IM $\Omega$ in \eqref{eq:info_matrix_dynamics}, the auxiliary vector $\Lambda$ in \eqref{eq:auxiliary_vector_dynamics}, and the estimates $\hat{\theta}$ in \eqref{eq:implementable_update_law} are integrals of locally bounded functions and are also continuous. Hence, the error signals $e$ and $r$ in \eqref{eq:e_error} and \eqref{eq:r_error}, respectively, are also continuous, and only the parameter estimation error $\tilde{\theta}$ in \eqref{eq:estimation_error} jumps such that $\tilde{\theta}(t_{\theta,i}^+) = \tilde{\theta}(t_{\theta,i}^-) + \Delta\theta_i$. Moreover, the IM dynamics in \eqref{eq:info_matrix_dynamics}, the forgetting matrix in \eqref{eq:forgetting_matrix}, and the integral regressor $\mathcal{Y}$ in \eqref{eq:integral_regressor} depend only on the measured $q$ and $\dot q$, and not on $\theta$; in particular, $\mathcal{Y}$ is continuous at $t_{\theta,i}$. Hence, a jump affects $\Omega$ only, the proof of Theorem~\ref{thm:info_matrix_bounds} does not use $\theta$, and the bounds in \eqref{eq:info_matrix_lower_bound}--\eqref{eq:info_matrix_upper_bound} remain valid when $\theta$ jumps. These bounds are used in Lemma~\ref{lem:mismatch_energy_bound} and Theorem~\ref{th:stability_parameter_jumps}.
\end{rem}

After a jump, the relationship in \eqref{eq:info_auxiliary_matrices_relationship} fails, and by \eqref{eq:analytical_update_law_parameter_jumps}, the Lyapunov derivative in \eqref{eq:lyapunov_derivative} gains the sign-indefinite term $-k_{\mathrm{df}}\tilde\theta^\top\tilde\Lambda$. To dominate it by $-k_{\mathrm{df}}\tilde\theta^\top\Omega\tilde\theta$, $\tilde\Lambda$ is measured in the $\Omega^{-1}$-weighted norm through the mismatch energy $\mathcal{W}:\mathbb{R}_{\geq t_0}\to\mathbb{R}_{\ge 0}\cup\{\infty\}$ defined as
\begin{equation}
    \label{eq:mismatch_energy}
    \mathcal{W}(t) \triangleq \lim\nolimits_{\eta \to 0^+}\tilde{\Lambda}^\top(t)[\Omega(t) + \eta\mathrm{I}_p]^{-1}\tilde{\Lambda}(t),
\end{equation}
where the auxiliary mismatch $\tilde{\Lambda}$ is defined in~\eqref{eq:auxiliary_mismatch}. The limit exists because the map $\eta\mapsto(\Omega+\eta\mathrm{I}_p)^{-1}$ is non-increasing, and it is finite if and only if $\tilde\Lambda(t)\in\operatorname{range}\{\Omega(t)\}$. In particular, $\mathcal{W}=\tilde\Lambda^\top\Omega^{-1}\tilde\Lambda\in\mathcal{L}_\infty$ whenever $\Omega\succ0$, and Lemma~\ref{lem:mismatch_energy_bound} shows that $\mathcal{W}(t)\le\bar{\mathcal{W}}_i\in\mathbb{R}_{\geq0}$ on the interval of existence. Whenever $\mathcal{W}(t)$ is bounded, the Cauchy--Schwarz inequality yields
\begin{equation}
    \label{eq:auxiliary_mismatch_upper_bound}
    \vert \xi^\top\tilde{\Lambda} \vert \leq \sqrt{\mathcal{W}}\sqrt{\xi^\top\Omega\xi},~\forall \xi\in\mathbb{R}^p.
\end{equation}


\begin{lem}
    \label{lem:mismatch_energy_bound}
    Let Assumptions \ref{assum:theta_bounds}-\ref{assum:parameter_jump_gap} hold, and consider any interval $[t_0,\sigma)$ on which the solution to the closed-loop error system in \eqref{eq:closed_loop_error_system} exists. Then, $\mathcal{W}(t) = 0$ for $t\in[t_0,t_{\theta,1})$, and $\mathcal{W}(t) \leq \bar{\mathcal{W}}_i\in\mathbb{R}_{\geq 0}$ for $t\in[t_{\theta,i},t_{\theta,i+1})\cap[t_0,\sigma)$, where
    \begin{equation}
        \label{eq:mismatch_energy_bound}
        \bar{\mathcal{W}}_i \triangleq \big( \textstyle\sum_{j=1}^i \big[\Vert\Omega^{1/2}(t_{\theta,j})\Delta\theta_j\Vert + \mathcal{E}^{1/2}_j\big] \big)^2,
    \end{equation}
    which is an upper bound that depends only on the solution over $[t_0,t_{\theta,i}]$.
\end{lem}

\begin{pf}
For $\eta\in\mathbb{R}_{>0}$, let $P_\eta:\mathbb{R}_{\geq t_0}\to\mathbb{R}^{p\times p}$ and $\mathcal{W}_\eta:\mathbb{R}_{\geq t_0}\to\mathbb{R}_{\geq 0}$ be defined as $P_\eta \triangleq (\Omega + \eta\mathrm{I}_p)^{-1}$ and $\mathcal{W}_\eta\triangleq\tilde\Lambda^\top P_\eta\tilde\Lambda$, where $P_\eta\succ0$ since $\Omega\succeq0$. By \eqref{eq:mismatch_energy}, $\mathcal{W}=\lim_{\eta\to0^+}\mathcal{W}_\eta$, and since $\eta\mapsto P_\eta$ is non-increasing, $\mathcal{W}_\eta \leq \mathcal{W} = \sup_{\eta>0}\mathcal{W}_\eta$. Because $\Omega$ is continuous at $t_{\theta,i}$, the matrix $P_\eta$ is the same just before and just after the jump. Let $\Vert\xi\Vert_\eta \triangleq \Vert P_\eta^{1/2}\xi\Vert = (\xi^\top P_\eta\xi)^{1/2},~\forall \xi\in\mathbb{R}^p$, so that $\mathcal{W}_\eta(t_{\theta,i}^{\pm}) = \Vert\tilde{\Lambda}^\pm\Vert_\eta^2$. Applying the triangle inequality to the mismatch energy at the jump instant in \eqref{eq:lambda_tilde_jump}, using $\Omega P_\eta\Omega \preceq \Omega$, and taking the supremum over $\eta$ yield
\begin{equation}
    \label{eq:bound_on_mismatch_energy1}
    \mathcal{W}^{1/2}(t_{\theta,i}^+) \leq \mathcal{W}^{1/2}(t_{\theta,i}^-) + \Vert\Omega^{1/2}(t_{\theta,i})\Delta\theta_i\Vert.
\end{equation}
Define the memory error $\tilde{\mathcal{\vartheta}}:\mathbb{R}_{\geq t_1}\to\mathbb{R}^p$ as
\begin{equation}
    \label{eq:memory_error}
    \tilde{\mathcal{\vartheta}} \triangleq \Omega^{-1}\tilde{\Lambda}.
\end{equation}
For $t\geq t_1$, $\Omega \succ 0$ by Theorem \ref{thm:info_matrix_bounds}. From \eqref{eq:info_matrix_dynamics} and \eqref{eq:forgetting_matrix}, $\Omega^{-1}F = \mu\mathcal{Y}^\top\mathcal{R}\mathcal{Y}$, and $\frac{d}{dt}(\Omega^{-1}) = \mu\mathcal{Y}^\top\mathcal{R}\mathcal{Y} - \Omega^{-1}\mathcal{Y}^\top\mathcal{Y}\Omega^{-1}$. Therefore, from \eqref{eq:auxiliary_mismatch_dynamics}, the dynamics of the memory error are given by $\dot{\tilde{\vartheta}} = -\Omega^{-1}\mathcal{Y}^\top (\mathcal{Y}\tilde{\vartheta} - \nu)$. From \eqref{eq:mismatch_energy}, $\mathcal{W} = \tilde{\vartheta}^\top\Omega\tilde{\vartheta}$. Therefore, since $\mathcal{R} \succ 0$ by Lemma \ref{lem:lower-bound_q_df_dynamics} and using \eqref{eq:memory_error}, the dynamics of the mismatch energy are given by
\begin{equation}
    \label{eq:mismatch_energy_dynamics}
    \dot{\mathcal{W}} = -\Vert\mathcal{Y}\tilde{\vartheta}\Vert^2 - \mu\Vert \mathcal{R}^{1/2}\mathcal{Y}\tilde{\Lambda}\Vert^2 + 2(\mathcal{Y}\tilde{\vartheta})^\top\nu,~t\geq t_1,~t\neq t_{\theta,i}.
\end{equation}
On $[t_0,t_1)$, $\dot{P}_\eta = -P_\eta\mathcal{Y}^\top\mathcal{Y}P_\eta$ and $\dot{\tilde{\Lambda}} = \mathcal{Y}^\top\nu$ from \eqref{eq:auxiliary_mismatch_dynamics}. Hence, by Young's inequality, $\dot{\mathcal{W}}_\eta =  2(\mathcal{Y}P_\eta\tilde{\Lambda})^\top\nu - \Vert\mathcal{Y}P_\eta\tilde{\Lambda}\Vert^2\leq\Vert\nu\Vert^2$. Integrating over $[s,t]\subset[t_{\theta,i},t_{\theta,i+1})\cap[t_0,t_1]$, where $t_{\theta,i}\leq s\leq t< t_{\theta,i+1}$, and taking the supremum over $\eta$ yield
\begin{equation}
    \label{eq:bound_on_mismatch_energy2}
    \mathcal{W}(t) \leq \mathcal{W}(s) + \textstyle\int_s^t \Vert\nu(\rho)\Vert^2 d\rho.
\end{equation}
On $[t_1,\infty)$, using \eqref{eq:mismatch_energy_dynamics} and Young's inequality also yields $\dot{\mathcal{W}} \leq \Vert\nu\Vert^2$. Concatenating the two branches at $t_1$ proves \eqref{eq:bound_on_mismatch_energy2} on every inter-jump interval $[t_{\theta,i},t_{\theta,i+1})$. In particular, $\mathcal{W}$ is non-increasing on $[t_{\theta,i}+\Delta t,t_{\theta,i+1})$ from \eqref{eq:window_residual_under_jump}. On $[t_0,t_{\theta,1})$, $\tilde{\Lambda}(t_0)=0$ in \eqref{eq:auxiliary_mismatch} since $\Omega(t_0)=\Lambda(t_0)=0$ from \eqref{eq:info_matrix_dynamics}-\eqref{eq:auxiliary_vector_dynamics}. $\nu\equiv 0$ on $[t_0,t_{\theta,1})$ by \eqref{eq:window_residual_under_jump}, and thus $\mathcal{W}(t) = 0,~\forall t\in[t_0,t_{\theta,1})$ from \eqref{eq:bound_on_mismatch_energy2}. For $t\in[t_{\theta,i},t_{\theta,i+1})$, \eqref{eq:window_residual_under_jump} and \eqref{eq:bound_on_mismatch_energy2} yield $\mathcal{W}^{1/2}(t) \leq \mathcal{W}^{1/2}(t^+_{\theta,i}) + \mathcal{E}^{1/2}_i$. Combining with \eqref{eq:bound_on_mismatch_energy1} and inducting over $i$ yield $\mathcal{W} \leq \bar{\mathcal{W}}_i$, as defined in \eqref{eq:mismatch_energy_bound}. By \eqref{eq:residual_energy}, $\bar{\mathcal{W}}_i$ involves only $\Omega(t_{\theta,j})$ and $\mathcal{Y}_{[t_\Delta,t_{\theta,j}]}$, $j\leq i$, which are determined on $[t_0,t_{\theta,i}]$.
\end{pf}


\begin{thm}
    \label{th:stability_parameter_jumps}
    \textit{\textbf{(Stability under parameter jumps)}} Let Assumptions \ref{assum:theta_bounds}-\ref{assum:parameter_jump_gap} hold. Then, the composite error $z$ in \eqref{eq:z_error} is ultimately bounded across parameter jumps in the sense that, for every jump $i\in\{1,\dots,k\}$ and all $t\in[s_i,t_{\theta,i+1})$, with $t_{\theta,k+1}\triangleq\infty$ (i.e., as $t\to\infty$ after the last jump, $i=k$). The composite error $z$ converges to a ball whose radius is set by the bound on the mismatch energy $\bar{\mathcal{W}}_i$ in \eqref{eq:mismatch_energy_bound} such that
    \begin{equation}
        \label{eq:stability_result_under_jumps}
        \Vert z(t)\Vert \leq \big(\tfrac{\beta_2}{\beta_1}\big)^{1/2}\Vert z(s_i^+)\Vert\exp\!\big(-\tfrac{\Xi_\Delta}{2\beta_2}(t-s_i)\big) + (\zeta_{\mathcal{W}}\bar{\mathcal{W}}_i)^{1/2},
    \end{equation}
    where $s_i = \max\{t_{\theta,i},t_1\}$, $\Xi_\Delta = \min\{\alpha,\lambda_{\min}\{k_1\},k_{\text{df}}\underline{\varrho}/2\}$, and $\zeta_{\mathcal{W}} = (k_{\text{df}}\beta_2)/(2\beta_1\Xi_\Delta)$.
\end{thm}

\begin{pf}
Let $[t_0,\sigma)$, $\sigma\in\mathbb{R}_{>t_0}\cup\{\infty\}$, be the maximal interval of existence of the closed-loop solution, as in the proof of Theorem~\ref{th:stability_result}. Between consecutive jumps, the right-hand side of the closed-loop system is continuous in $t$, and at each $t_{\theta,i}$, the solution is continued from its left limit (Remark~\ref{rem:estimation_error_mismatch}). Set $t_{\theta,0}\triangleq t_0$, $\bar{\mathcal{W}}_0\triangleq0$, and $V(t_{\theta,0}^+)\triangleq V(t_0)$, and let $I_i\triangleq[t_{\theta,i},\min\{\sigma,t_{\theta,i+1}\})$ for $i\in\{0,\dots,k\}$. The proof proceeds by induction on $i$ with the induction hypothesis $H_i$: $\sigma>t_{\theta,i}$. $H_0$ holds trivially. Assume that $H_i$ holds for some $i\in\{0,\dots,k\}$.

\emph{Step 1 (data fixed at the jump):} Since $[t_0,t_{\theta,i}]\subset[t_0,\sigma)$ is compact and the solution is continuous, $q$ and $\dot q$ are bounded on $[t_0,t_{\theta,i}]$. Hence, $\bar y_j^-$ and $\mathcal{E}_j$ in \eqref{eq:residual_energy} are finite for every $j\le i$, and Lemma~\ref{lem:mismatch_energy_bound} yields $\mathcal{W}(t)\le\bar{\mathcal{W}}_i<\infty$ for all $t\in I_i$, where $\bar{\mathcal{W}}_i$ is determined by the solution on $[t_0,t_{\theta,i}]$ (for $i=0$, $\mathcal{W}\equiv0$ on $I_0$). Moreover, for $i\ge1$, by the continuity of $e$ and $r$ in \eqref{eq:e_error} and \eqref{eq:r_error}, respectively, and Remark~\ref{rem:estimation_error_mismatch}, $\|z(t_{\theta,i}^+)\|\le\|z(t_{\theta,i}^-)\|+\|\Delta\theta_i\|$, so $V(t_{\theta,i}^+)\le\beta_2(\|z(t_{\theta,i}^-)\|+\|\Delta\theta_i\|)^2<\infty$ by \eqref{eq:rayleigh_relation}, $H_i$, and Assumption~\ref{assum:theta_bounds}.

\emph{Step 2 (Lyapunov analysis on $I_i$):} Consider the Lyapunov function $V$ in \eqref{eq:lyapunov_function}, which satisfies \eqref{eq:rayleigh_relation} for every $\theta\in\Theta$ by Assumption \ref{assum:theta_bounds}. Using the update law in \eqref{eq:analytical_update_law_parameter_jumps} and the bound in \eqref{eq:auxiliary_mismatch_upper_bound}, which applies because $\mathcal{W}<\infty$ on $I_i$, the time derivative of the Lyapunov function can be rederived, for almost all $t\in I_i$, as
\begin{equation}
    \label{eq:lyapunov_derivative_under_jumps}
    \dot{V} \leq -\alpha\Vert e\Vert^2 - \lambda_{\min}\{k_1\}\Vert r\Vert^2 - k_{\text{df}}a^2 + k_{\text{df}}a\mathcal{W}^{1/2},
\end{equation}
where $a \triangleq (\tilde{\theta}^\top\Omega\tilde{\theta})^{1/2}$.

\emph{Case 1:} If $t\in I_i\cap[t_0,t_1)$, $\Omega\succeq0$ only, and using $-a^2 + a\mathcal{W}^{1/2} \leq \mathcal{W}/4$ by completing the squares, the inequality in \eqref{eq:lyapunov_derivative_under_jumps} yields $\dot{V} \leq -\alpha\Vert e\Vert^2 - \lambda_{\min}\{k_1\}\Vert r\Vert^2 + \tfrac{k_{\text{df}}}{4}\mathcal{W}$. Integrating this inequality with $\mathcal{W} \leq \bar{\mathcal{W}}_i$ by Lemma \ref{lem:mismatch_energy_bound} yields
\begin{equation}
    \label{eq:lyapunov_derivative_inequality_under_jumps_no_fe_final}
    V(t) \leq V(t_{\theta,i}^+) + \tfrac{k_{\text{df}}}{4}\bar{\mathcal{W}}_i(t - t_{\theta,i}),~t\in I_i\cap[t_0,t_1).
\end{equation}
\emph{Case 2:} If $t\in I_i\cap[t_1,\infty)$ (then $t_1<\sigma$, so $\underline{\varrho}$ in Theorem~\ref{thm:info_matrix_bounds} is well defined), then $a^2 \geq \underline{\varrho}\Vert\tilde{\theta}\Vert^2$ by Theorem \ref{thm:info_matrix_bounds}, whose lower bound \eqref{eq:info_matrix_lower_bound} holds on $[t_1,\sigma)$ without a uniform bound on $\mathcal{Y}$. Using \eqref{eq:rayleigh_relation} and Young's inequality, the inequality in \eqref{eq:lyapunov_derivative_under_jumps} yields
\begin{equation}
    \label{eq:lyapunov_derivative_inequality_under_jumps_fe}
    \dot{V} \leq -\tfrac{\Xi_\Delta}{\beta_2}V + \tfrac{k_{\text{df}}}{2}\mathcal{W}.
\end{equation}
By the Comparison Lemma \cite[Lemma 3.4]{Khalil2002}, the solution to \eqref{eq:lyapunov_derivative_inequality_under_jumps_fe}, using \eqref{eq:rayleigh_relation} and $\mathcal{W}\le\bar{\mathcal{W}}_i$, satisfies $V(t)\le V(s_i^+)\exp(-\Xi_\Delta(t-s_i)/\beta_2)+k_{\mathrm{df}}\beta_2\bar{\mathcal{W}}_i/(2\Xi_\Delta)$ and, hence, yields \eqref{eq:stability_result_under_jumps} for all $t\in I_i\cap[s_i,\infty)$. 

\emph{Step 3 (bounds independent of $\sigma$ and continuation):} By \eqref{eq:lyapunov_derivative_inequality_under_jumps_no_fe_final} and \eqref{eq:lyapunov_derivative_inequality_under_jumps_fe}, $V \leq \bar{V}_i \triangleq V(t_{\theta,i}^+) + \tfrac{k_{\text{df}}}{4}\bar{\mathcal{W}}_i(t_1 - t_0) + \zeta_{\mathcal{W}}\bar{\mathcal{W}}_i$ on $I_i$, a bound independent of $\sigma$. Hence, by \eqref{eq:lyapunov_function}, $e,r,\tilde{\theta}\in\mathcal{L}_\infty$. Following a signal chasing similar to the one in Theorem \ref{th:stability_result}, $q,\dot{e},\dot{q},y_2,\Phi,\Psi,\mathcal{Y},\Omega\in\mathcal{L}_\infty$. In particular, together with $H_i$, $\|\mathcal{Y}\|\le\bar y$ on $[t_0,\min\{\sigma,t_{\theta,i+1}\})$ with $\bar y$ independent of $\sigma$, so $\Omega\preceq\bar\varrho \mathrm{I}_p$ by \eqref{eq:info_matrix_upper_bound}. Applying \eqref{eq:auxiliary_mismatch_upper_bound} with $\xi=\tilde{\Lambda}$ yields $\Vert\tilde{\Lambda}\Vert \leq (\bar{\mathcal{W}}_i\bar{\varrho})^{1/2}$, so $\Lambda\in\mathcal{L}_\infty$ from \eqref{eq:auxiliary_mismatch}. Consequently, $\dot{\hat{\theta}}\in\mathcal{L}_\infty$ from \eqref{eq:analytical_update_law_parameter_jumps}. Thus, $\tau,\mathcal{U}\in\mathcal{L}_\infty$ from \eqref{eq:control_input} and \eqref{eq:auxiliary_input_function}, $\dot{\Omega},\dot{\Lambda}\in\mathcal{L}_\infty$ from \eqref{eq:info_matrix_dynamics} and \eqref{eq:auxiliary_vector_dynamics}, and $\ddot{q}\in\mathcal{L}_\infty$ from \eqref{eqn:uncertain_el_dynamics}. Since all bounds are independent of $\sigma$, the solution is bounded on $[t_0,\min\{\sigma,t_{\theta,i+1}\})$. If $\sigma\le t_{\theta,i+1}<\infty$, it could be continued beyond $\sigma$, contradicting maximality. Hence, $\sigma>t_{\theta,i+1}$ if $i<k$, i.e., $H_{i+1}$ holds, and $\sigma=\infty$ if $i=k$. Because $k$ is finite by \eqref{eq:piecewise-constant_theta}, the induction ends with the step $i=k$. Therefore, the solution exists on $[t_0,\infty)$, $I_i=[t_{\theta,i},t_{\theta,i+1})$ for every $i$, \eqref{eq:stability_result_under_jumps} holds on $[s_i,t_{\theta,i+1})$ for every $i\in\{1,\dots,k\}$, and all signals are bounded $\forall t\geq t_0$, since the bounds obtained on $I_0,\dots,I_k$, which depend on $i$, are finitely many.
\end{pf}

\section{Experiments}
\label{sec:experiments}

\subsection{Experimental Protocol}
\label{sec:experimental_protocol}

Experiments were conducted on a planar two-link robot to evaluate the performance of the controller in~\eqref{eq:control_input} and the adaptive update law in~\eqref{eq:implementable_update_law}. The uncertain Euler-Lagrange dynamics in \eqref{eqn:uncertain_el_dynamics} for this robot manipulator follow the same structure as in \cite{parikh2019} and require the estimation of $p=5$ parameters for $n=2$ joints: three inertia parameters ($\hat{\theta}_1,\hat{\theta}_2,\hat{\theta}_3$), two viscous-damping parameters ($\hat{\theta}_4,\hat{\theta}_5$), and no gravity terms. The desired trajectories were defined as $q_d(t) = S(t)[35\sin(1.89 t),~25\cos(2.5 t)]^\top$ $^\circ$, i.e., amplitudes of $35^\circ$ and $25^\circ$ at $0.3$ and $0.4$ Hz, where $S(t) = \frac{1}{4}\sum_{(t_a,t_b)}[(1 + \tanh((t - t_{a})/t_s)(1 - \tanh((t - t_{b})/t_s)]$, where the sum runs over the operation regions $(t_a,t_b)\in\{(0,90),(120,210),(240,330)\}$~s, and $t_s = 0.6$~s. These trajectories define three 90-second operation regions (sinusoidal reference) separated by 30-second zero-reference regions, while the hyperbolic tangent functions ensure smooth transitions. To recreate the piecewise-constant parameter changes introduced in Assumption \ref{assump:piecewise_constant_theta}, a 2.27-kg load was attached to the end of the second link during the first zero-reference region and removed during the second. In other words, the operation regions correspond to no-load (N1), weighted (W), and back to no-load (N2).\\
The developed IDF controller was compared with exponential forgetting (EF) \cite{hagglund1985} and integral concurrent-learning (ICL) \cite{parikh2019}. EF uses the IM dynamics $\dot{\Omega}_{\text{ef}} = -\ell\Omega_{\text{ef}} + \mathcal{Y}^\top\mathcal{Y},~\Omega_{\text{ef}}(0) = \mathrm{O}_{p\times p}$, where $\Omega_{\text{ef}}\in\mathbb{R}^{p\times p}$ is the EF's IM and $\ell\in\mathbb{R}_{>0}$ is a constant forgetting factor. ICL utilizes the update law $\dot{\hat{\theta}}(t) \triangleq \Gamma y_2^\top r - k_{\text{cl}}\Gamma\sum_{h=1}^{N}\mathcal{Y}_h^\top(\mathcal{U}_h - \mathcal{Y}_h\hat{\theta})$, where $k_{\text{cl}}\in\mathbb{R}_{>0}$ is a selectable control gain, and $N=20$ is the history stack (HS) size. To improve robustness to parameter changes and ensure a fair comparison with forgetting-based methods, the ICL variation implemented here accepts a new pair $(\mathcal{Y},\mathcal{U})$ when $\|\mathcal{Y}^\top\mathcal{Y}-\mathcal{Y}_{\mathrm{last}}^\top\mathcal{Y}_{\mathrm{last}}\|^2/ \|\mathcal{Y}^\top\mathcal{Y}\|\ge\epsilon_{cl}$, where $\mathcal{Y}_{\mathrm{last}}$ is the most recently stored regressor; and once the stack is full, the new pair replaces the oldest stored pair whose replacement keeps $\lambda_{\min}\{\sum_h\mathcal{Y}_h^\top\mathcal{Y}_h\}\ge\varepsilon_{cl}$; rather than continuously maximizing the minimum eigenvalue as in the conventional ICL implementation \cite{parikh2019}. The corresponding adaptive update laws were computed continuously and without interruption or alteration across all experiments and controllers. IDF's gains were selected as $\alpha = 5.0$, $k_1 = \text{diag}([3.0~1.5])$, $\Gamma = 0.05~\mathrm{I}_p$, $\hat{\theta}(t_0) = \mathrm{O}_{p\times 1}$, $\Delta t=0.2$, $k_{\text{df}} = 25.0$, $\mu = 5.0$, and $\eta = 0.05$. EF and ICL use the same common gains, with $\ell =  0.6$ for EF and $k_{\text{cl}} = 5.0$, $\varepsilon_{\text{cl}}  = 0.01$, and $\epsilon_{\text{cl}} = 0.05$ for ICL. The uFE condition was monitored by computing the IM's minimum eigenvalue, and forgetting was activated at the first instant at which $\lambda_{\min}\{\Omega\}>\varepsilon$, with $\varepsilon=0.005$, which defines $t_1$.\\
Ten six-minute trials were performed for each controller to allow systematic comparisons. The 30 trials were organized in 10 blocks, each containing one trial per controller in randomized order. All metrics were computed separately for each trial, controller, and operation region $[t_a,t_b]$. For each joint, the tracking convergence time was defined, measured from $t_a$, as the first time after which the moving RMS value of that joint's tracking error, computed over a trailing window of one period of its desired trajectory, remained below 10\% of its desired amplitude until $t_b$. For each joint, the region was then split into a transient segment, from $t_a$ to that joint's tracking convergence time, and a steady-state segment, from that time to $t_b$. RMS and peak values of that joint's tracking error and control input were computed for each region. The two joints were combined for the tracking error by taking the mean of their RMS values (denoted $e_{\mathrm{RMS}}$), the larger of their peak values (denoted $e_{\max}$), and the tracking convergence time of a region as the later of the two joints' convergence times, i.e., the time at which both joints had converged. The parameter-estimation convergence time was defined for the whole vector of estimates: the steady-state estimate $\hat\theta_{\mathrm{ss}}$ was taken as the mean of $\hat\theta$ over the last 10\% of the region (9~s), and the convergence time, measured from $t_a$, as the first time after which $\|\hat\theta(t)-\hat\theta_{\mathrm{ss}}\|$ remained below 10\% of the excursion $\|\hat\theta_{\mathrm{ss}}-\hat\theta(t_a)\|$ until $t_b$. Each metric is summarized by its mean $\pm$ sample standard deviation over the 10 trials, and each controller was compared with the IDF baseline using a two-sided Wilcoxon signed-rank test at the 5\% significance level. \\
Experiments were conducted using a custom two-link planar robot actuated by quasi-direct-drive electric motors (AK 10-9, CubeMars) and powered by two parallel LiPo batteries. The controller was implemented in MATLAB/Simulink R2018a on a desktop computer, with motor communication established via a PCAN-USB FD CAN adapter (Peak-System) at a sampling rate of 1kHz.

\subsection{Results and Discussion}
\label{sec:results_discussion}

Table~\ref{tab:tracking_error} reports $e_{\mathrm{RMS}}$ and $e_{\max}$ in the transient and steady-state segments of each operation region. During transients, the three controllers exhibit comparable performance, with RMS differences of approximately 0.2$^\circ$ and ICL or EF occasionally outperforming IDF in certain operating regions. After convergence, however, IDF achieves the lowest RMS and peak errors in most regions, either reducing or generating comparable steady-state errors to those achieved by EF. These results suggest that IDF trades a negligible transient penalty for a consistent and often substantial improvement in steady-state tracking.\\
Control inputs, combined across joints in the same way as the tracking errors, were comparable across all three controllers. The IDF peak control inputs remained bounded throughout all operation and zero-reference regions, consistent with the stability analysis in Sections~\ref{sec:stability_analysis_no_param_jumps}-\ref{sec:stability_analysis_param_jumps}. Both the RMS and peak control efforts were similar across controllers during transient and steady-state operation. Peak inputs reached roughly 5.5~Nm in the most demanding region (i.e., W region) and about 2~Nm elsewhere, with the largest difference between controllers remaining below 0.2~Nm. Overall, these results indicate that IDF achieves improved tracking performance without increasing control effort.


\begin{table}[!t]
  \centering
  \caption{RMS and peak error norms ($^\circ$), $e_{\text{RMS}}$ and $e_{\max}$, by operation region in their transient and steady-state segments, combined across joints as the mean and the maximum, respectively (see Section~\ref{sec:experimental_protocol}). Values are mean~$\pm$~std over 10 trials. N1: no-load, W: weighted, and N2: back to no-load.}
  \label{tab:tracking_error}
  \small
  \setlength{\tabcolsep}{4pt}
  \begin{tabular*}{\columnwidth}{@{\extracolsep{\fill}}l ccc@{}}
    \toprule
    Region & ICL & EF & IDF \\
    \midrule
    \multicolumn{4}{@{}l}{\seg{$e_{\text{RMS}}$ ($^\circ$)}{transient}} \\
    \reg{N1} & 3.56\,$\pm$\,0.09 & 3.57\,$\pm$\,0.04\sig & 3.53\,$\pm$\,0.03 \\
    \reg{W} & 3.52\,$\pm$\,0.13\sig & 3.38\,$\pm$\,0.20\sig & 3.76\,$\pm$\,0.05 \\
    \reg{N2} & 2.96\,$\pm$\,0.12 & 3.07\,$\pm$\,0.04\sig & 2.98\,$\pm$\,0.08 \\
    \cmidrule(l){1-4}
    \multicolumn{4}{@{}l}{\seg{$e_{\text{RMS}}$ ($^\circ$)}{steady state}} \\
    \reg{N1} & 0.86\,$\pm$\,0.02\sig & 0.79\,$\pm$\,0.01\sig & 0.74\,$\pm$\,0.02 \\
    \reg{W} & 1.05\,$\pm$\,0.02\sig & 0.91\,$\pm$\,0.04 & 0.91\,$\pm$\,0.01 \\
    \reg{N2} & 1.26\,$\pm$\,0.02\sig & 1.10\,$\pm$\,0.01\sig & 0.95\,$\pm$\,0.03 \\
    \specialrule{1pt}{3pt}{3pt}
    \multicolumn{4}{@{}l}{\seg{$e_{\max}$ ($^\circ$)}{transient}} \\
    \reg{N1} & 13.90\,$\pm$\,0.17 & 13.91\,$\pm$\,0.18 & 13.96\,$\pm$\,0.16 \\
    \reg{W} & 8.87\,$\pm$\,0.77\sig & 8.82\,$\pm$\,0.52\sig & 7.96\,$\pm$\,0.29 \\
    \reg{N2} & 5.17\,$\pm$\,0.21\sig & 5.73\,$\pm$\,0.14\sig & 5.58\,$\pm$\,0.14 \\
    \cmidrule(l){1-4}
    \multicolumn{4}{@{}l}{\seg{$e_{\max}$ ($^\circ$)}{steady state}} \\
    \reg{N1} & 3.39\,$\pm$\,0.29\sig & 3.09\,$\pm$\,0.09\sig & 2.68\,$\pm$\,0.12 \\
    \reg{W} & 5.02\,$\pm$\,0.41\sig & 4.03\,$\pm$\,0.64 & 3.97\,$\pm$\,0.23 \\
    \reg{N2} & 3.85\,$\pm$\,0.09\sig & 3.59\,$\pm$\,0.12 & 3.66\,$\pm$\,0.24 \\
    \bottomrule
  \end{tabular*}

  \smallskip
  \begin{minipage}{\columnwidth}
    \footnotesize
    $\star$~Significant mean difference from the IDF baseline ($p<0.05$).
  \end{minipage}
\end{table}


\begin{table}[!t]
  \centering
  \caption{Tracking and parameter-estimation convergence times by operation region, measured from the start of each region. Tracking times correspond to the later of the two joints (see Section~\ref{sec:experimental_protocol}). Values are mean~$\pm$~std over 10 trials. N1: no-load, W: weighted, and N2: back to no-load.}
  \label{tab:convergence}
  \small
  \setlength{\tabcolsep}{4pt}
  \begin{tabular*}{\columnwidth}{@{\extracolsep{\fill}}l ccc@{}}
    \toprule
    Region & ICL & EF & IDF \\
    \midrule
    \multicolumn{4}{@{}l}{\textit{Tracking convergence (s)}} \\
    \reg{N1} & 7.06\,$\pm$\,0.91 & 6.78\,$\pm$\,0.04\sig & 6.68\,$\pm$\,0.07 \\
    \reg{W} & 16.54\,$\pm$\,0.06\sig & 13.39\,$\pm$\,3.53\sig & 6.67\,$\pm$\,0.03 \\
    \reg{N2} & 25.84\,$\pm$\,1.21\sig & 24.63\,$\pm$\,0.58\sig & 12.88\,$\pm$\,2.25 \\
    \specialrule{1pt}{3pt}{3pt}
    \multicolumn{4}{@{}l}{\textit{Parameter-estimation convergence (s)}} \\
    \reg{N1} & 49.98\,$\pm$\,1.52\sig & 40.67\,$\pm$\,3.42\sig & 26.89\,$\pm$\,5.78 \\
    \reg{W} & 52.29\,$\pm$\,0.92\sig & 37.18\,$\pm$\,2.80\sig & 26.30\,$\pm$\,1.55 \\
    \reg{N2} & 58.70\,$\pm$\,1.76\sig & 49.51\,$\pm$\,0.86\sig & 32.82\,$\pm$\,8.94 \\
    \bottomrule
  \end{tabular*}

  \smallskip
  \begin{minipage}{\columnwidth}
    \footnotesize
    $\star$~Significant mean difference from the IDF baseline ($p<0.05$).
  \end{minipage}
\end{table}

Table~\ref{tab:convergence} lists the tracking and parameter-estimation convergence times defined in Section~\ref{sec:experimental_protocol}. IDF achieves the fastest convergence among the three controllers for both metrics across all operation regions, and the difference is significant in every comparison except the tracking convergence in N1 against ICL ($6.68$ and $7.06$~s, respectively). Consistently, the transient RMS errors of ICL and IDF in N1 are also not
significantly different (Table~\ref{tab:tracking_error}). The largest advantage is observed in parameter-estimation convergence, where IDF reduces convergence times by roughly half compared with ICL and EF, e.g., $26.9$~s versus $50.0$~s (ICL) and $40.67$~s (EF) in N1.


\begin{figure}[!t]
    \centering
    \includegraphics[width=\columnwidth]{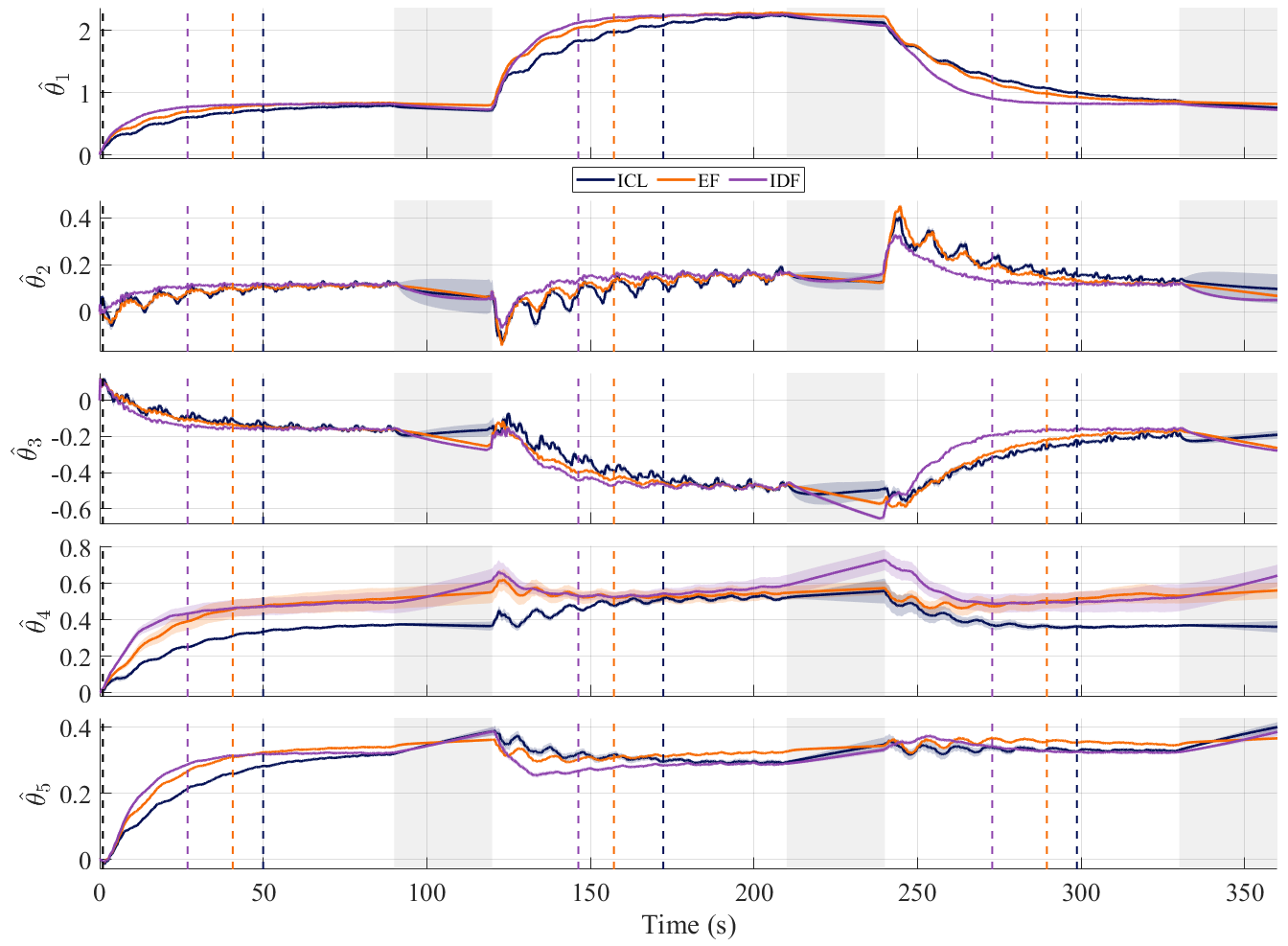}
    \caption{Evolution of adaptive estimates over the entire trial for ICL, EF, and IDF, shown as the mean (solid line) $\pm$ std (shaded region). Gray shaded regions indicate zero-reference regions. Vertical dashed colored lines denote the average parameter-estimation convergence time for each controller within each operation region, while vertical dashed black lines indicate the time at which the uFE condition in Definition \ref{def:fe_condition} is satisfied.}
    \label{fig:adaptive_estimates}
\end{figure}


\begin{figure}[!t]
    \centering
    \includegraphics[width=\columnwidth]{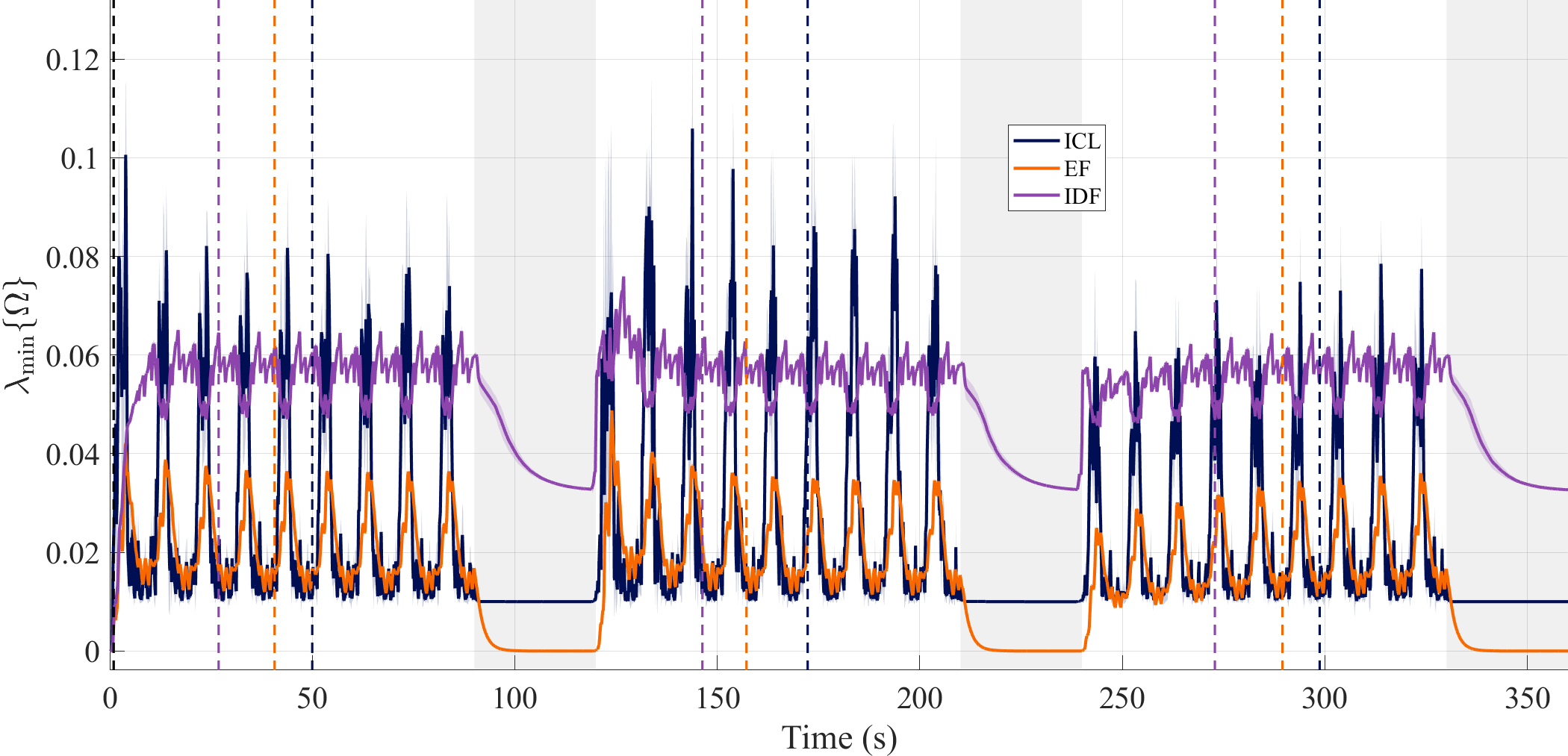}
    \caption{Minimum eigenvalue of the information matrix/history stack for ICL, EF, and IDF, shown as the mean (solid line) $\pm$ std (shaded region). Gray shaded regions indicate zero-reference regions. Vertical dashed colored lines denote the average parameter-estimation convergence time for each controller within each operation region, while vertical dashed black lines indicate the time at which the uFE condition in Definition \ref{def:fe_condition} is satisfied.}
    \label{fig:minimum_eigenvalue}
\end{figure}
Fig.~\ref{fig:adaptive_estimates} illustrates the average evolution over 10 trials of the adaptive estimates and marks the corresponding convergence times using vertical dashed lines. IDF settles to each steady-state value first, consistent with the convergence markers, and exhibits smoother estimates than ICL and EF. Additionally, IDF consistently recovers the original no-load parameter values after the load is removed in the N2 regions, demonstrating its robustness to parameter changes. In contrast, ICL shows larger deviations in some zero-reference regions, e.g., the first and third zero-reference regions of $\hat{\theta}_2$. These deviations may be attributed to its update law freezing the ICL term during zero-reference regions and relying exclusively on the changes in the gradient-based component. The third inertia estimate, $\hat{\theta}_3$, stays negative for all controllers. Although physically unrealistic, this behavior is a known artifact of adaptive control in real-world experiments~\cite{casas2023}, and may result from disturbances, delays, or unmodeled dynamics.\\
The parameter-estimation behavior is further explained by Fig.~\ref{fig:minimum_eigenvalue}, which shows the average minimum eigenvalue of the IM for the forgetting-based methods (EF, IDF) and of the HS for ICL. EF exhibits the well-known estimator windup, with its minimum eigenvalue collapsing to zero during zero-reference regions. ICL's HS remains positive because updates to it are gated by the $\epsilon_{\text{cl}}$ threshold. In the zero-reference regions, the incoming data does not meet this threshold, so the HS is never updated and holds its last positive value, keeping the lower bound non-zero. In contrast, IDF extracts more from the same data as its minimum eigenvalue is consistently holding its value under excitation and, crucially, does not collapse to zero in the zero-reference regions but settles to a non-zero value (consistent with Theorem \ref{thm:info_matrix_bounds}). This sustained IM conditioning enabled IDF's improved tracking and parameter estimation.

\section{Conclusion}
\label{sec:conclusion}

This paper presented a closed-loop nonlinear adaptive controller with oblique directional forgetting (DF) that simultaneously achieves kinematic tracking and parameter estimation for an uncertain Euler-Lagrange system with time-varying unknown parameters. To avoid higher-order derivatives and satisfy uniformly persistent excitation (uPE) and uniformly finite excitation (uFE), the control design employs a forgetting matrix, an information matrix (IM), and an auxiliary vector built from integral regressors. A Lyapunov-based analysis showed that, under uFE and uPE within a subspace, the IM remains uniformly positive definite and bounded, which yields global exponential tracking and parameter-estimation convergence in the absence of parameter jumps. Under piecewise-constant parameter jumps, the composite error converges exponentially to a ball whose radius is set by the information-weighted jump sizes, i.e., an ultimately bounded result. Experiments on a planar robot manipulator validated the approach against integral concurrent learning and exponential forgetting. Overall, integral DF delivers faster tracking and parameter-estimation convergence and lower steady-state tracking errors at comparable control effort. Moreover, it maintains the IM well-conditioned enough to recover consistent parameter estimates across load changes. Future work will apply the developed integral-DF framework to physical human--robot interaction, e.g. assistive exoskeletons, where the parameters of the coupled human--robot dynamics change across users, tasks, and with muscle fatigue.


\bibliographystyle{unsrt}        
\bibliography{references}           




\end{document}